\documentclass[11pt,a4paper]{article}
\usepackage[margin=29mm,top=27mm,bottom=28mm]{geometry}
\usepackage{amsmath,amssymb,microtype}
\usepackage{booktabs}
\usepackage{xcolor}
\definecolor{ink}{RGB}{18,55,83}
\usepackage[hypertexnames=false,colorlinks=true,
linkcolor=ink,citecolor=ink,urlcolor=ink]{hyperref}

\hypersetup{
    pdftitle={Superdiffusive transport in coherent asymmetric exclusion},
    pdfauthor={Bodhayan Roy and Rohit Sarma Sarkar}
}

\newcommand{\lname}[1]{{\small\texttt{#1}}}
\newcommand{\paperTitle}{Superdiffusive transport in coherent asymmetric exclusion}

\title{\paperTitle}
\author{Bodhayan Roy \and Rohit Sarma Sarkar}
\date{}
\begin{document}

\pdfbookmark[1]{Superdiffusive transport in coherent asymmetric exclusion}{title}

\begin{center}

{\LARGE\bfseries\color{ink}
Superdiffusive transport in\\[3pt]
coherent asymmetric exclusion\par}

\vspace{12pt}

{\large
Bodhayan Roy$^{1}$\qquad\qquad
Rohit Sarma Sarkar$^{2}$\par}

\vspace{8pt}

{\small\itshape
$^{1}$\,Department of Mathematics, Indian Institute of Technology Kharagpur, 
Kharagpur 721302, India\\[4pt]
$^{2}$\,Centre for Computational and Data Sciences, 
Indian Institute of Technology Kharagpur, 
Kharagpur 721302, India\par}

\end{center}

\begin{abstract}
We study an infinite chain with asymmetric exclusion jumps, coherent nearest-neighbour hopping and a translation-invariant finite-range diagonal interaction. For every fixed real hopping strength and every Bernoulli density strictly between zero and one, we prove that the centered second moment of the stationary density response grows as $\Theta(t^{4/3})$. The same two-sided bound holds for the squared norm of the integrated projected current. Consequently the finite-time spin transport coefficient of Ampelogiannis and Doyon grows as $\Theta(t^{1/3})$. We compare the quantum and classical resolvent forms on diagonal observables uniformly in the volume. A dissipation estimate controls the coherent part of the current. An argument for contraction semigroups then converts the low-frequency estimate into bounds at every sufficiently large time. The results concern second moments and integrated currents, leaving the limiting density profile open.
\end{abstract}

\paragraph{The transport question.}
In the stationary asymmetric simple exclusion process (ASEP), a localized density perturbation spreads about a moving characteristic. Its centered second moment grows faster than linearly~\cite{BS}. What happens if particles can also hop coherently between neighbouring sites? The mean stationary current stays the same, yet the time evolution of a diagonal observable now creates off-diagonal matrix elements. Those coherences feed back into the density, so the mean current alone cannot decide the spreading exponent.

\paragraph{Two comparisons.}
We first eliminate the coherences at a fixed positive Laplace frequency. The resulting correction to the classical generator has a uniform bound in the classical Dirichlet form. This gives a comparison even in the presence of drift. The real resolvent form of the density-projected current has order $z^{-1/3}$ as $z\downarrow0$. The second comparison uses the additivity of an integrated orbit under time translation. A small value at one large time would force small values at all its multiples, contradicting the resolvent bound at a suitable frequency. This yields a lower bound at each large time without a monotonicity assumption.

\paragraph{Two measurements.}
The second moment of the response involves one evolved density. Spin transport instead pairs two currents evolved for two independently chosen times~\cite{AD}. Dissipation makes the distinction essential. We compute the difference between the two measurements and identify the positive contribution that survives the irreversibility subtraction in spin transport.

More precisely, let $M$ denote the centered moment, $M_{\mathrm{fb}}$ the uncentered moment with both density fields evolved, and $K_f$ the squared norm of the integrated projected current. We show that
\[
   M(t)-\tfrac12 M_{\mathrm{fb}}(t)=K_f(t),\qquad
   \mathfrak L_{\mathrm{AD}}(t)=4K_f(t)/t.
\]
The factor four converts the occupation variable to spin. We use the transport observable of \cite{AD} and prove the needed projection property within this model.

Sections 2--4 give the resolvent comparison and the classical input. Section 5 treats the abstract semigroup question. Sections 6--7 relate the two measurements to the integrated current. The final sections discuss the scope of the theorem and the accompanying Lean proofs.

\section{Model, observables, and theorem}

\subsection{Microscopic dynamics}

On $\mathbb Z$, let $b_i$ be the hard-core annihilation operator, $n_i=b_i^\dagger b_i$, and
\[
U_i=b_{i+1}^\dagger b_i.
\]

Thus $U_i$ moves a particle to the right across bond $(i,i+1)$. The jump operators for the two directions are separate. Choose
\[
p,q\geq 0,\qquad c=p+q>0,\qquad a=p-q\ne 0,
\qquad r=c/2,\qquad J\in\mathbb R.
\]

All parameters are fixed before the long-time limit. The Hamiltonian interaction is
\[
H=J\sum_i(U_i+U_i^\dagger)+H_{\mathrm{diag}},
\]
where $H_{\mathrm{diag}}$ is a translation-invariant finite-range interaction, diagonal in the occupation basis, with uniformly bounded local terms. More explicitly, choose a radius $d\geq 0$ and a real function $h$ of the occupation bits in $[-d,d]$. The diagonal energy on a periodic configuration $\eta$ is
\[
  \sum_i h\big((\eta_{i+y})_{-d\le y\le d}\big).
\]
A finite collection of diagonal interactions can be combined into one such rule by translating their supports into a common window and adding the local energies. This includes arbitrary fixed XXZ density-density coupling. On the line the interaction defines a local commutator, since only finitely many terms meet the support of a local observable.

The forward Heisenberg generator is
\begin{equation}
\begin{aligned}
G(X)={}&i[H,X]\\
&+\sum_i p\left(U_i^\dagger XU_i-\frac12\{U_i^\dagger U_i,X\}\right)\\
&+\sum_i q\left(U_i XU_i^\dagger-\frac12\{U_iU_i^\dagger,X\}\right).
\end{aligned}
\tag{1}
\end{equation}

For $0<\rho<1$, the stationary state is the Bernoulli product state
\[
\omega_\rho=\bigotimes_i\left((1-\rho)|0\rangle\langle0|+
\rho|1\rangle\langle1|\right).
\]

Write $\xi_i=n_i-\rho$ and $\chi=\rho(1-\rho)$. Unless specified otherwise, our observables are particle neutral, meaning that they commute with the total particle number on their support. The state is tracial on this neutral algebra.

\subsection{Spatial covariance space and physical quantities}

We take inner products conjugate-linear in their first argument. Write $\tau_x$ for translation by $x$. The local connected inner product is
\[
\langle A,B\rangle_0=
\omega_\rho(A^\dagger B)-
\omega_\rho(A^\dagger)\omega_\rho(B).
\]

For centered local neutral observables define
\begin{equation}
\langle A,B\rangle_1
=\sum_{x\in\mathbb Z}\omega_\rho((\tau_x A)^\dagger B).
\tag{2}
\end{equation}

Quotient by the zero-norm vectors and complete to obtain $\mathcal H_1$. Translates have the same class, so spatial gradients vanish. Write $\Phi_t$ for the Heisenberg evolution on the quasi-local algebra and for its induced action on $\mathcal H_0$, the completion for the connected inner product modulo null vectors. Section 3 constructs the contraction semigroup $T_t[A]=[\Phi_t A]$ on $\mathcal H_1$ using local truncations. We evaluate products at specified sites before taking the spatial quotient. Indeed $[\xi_0]=[\xi_1]$ in $\mathcal H_1$, whereas the respective initial pairings with $\xi_0$ in $\mathcal H_0$ are $\chi$ and zero. We use $G$ for the generator of the appropriate action. We use the same letter for a local observable and its class in spatially summed pairings.

The right-oriented current and characteristic velocity are
\begin{equation}
\begin{aligned}
j_i&=-iJ(U_i-U_i^\dagger)
+p n_i(1-n_{i+1})-q(1-n_i)n_{i+1},\\
\bar j&=a\chi,\qquad v=a(1-2\rho).
\end{aligned}
\tag{3}
\end{equation}

The projected current is the class
\begin{equation}
f=[j_0-\bar j-v\xi_0]
=f_D+f_Q,\quad
f_D=-a\xi_0\xi_1,\quad
f_Q=-iJ(U_0-U_0^\dagger).
\tag{4}
\end{equation}

For $z>0$ define the real quadratic form
\begin{equation}
R_G(h,z)=\operatorname{Re}\langle h,(z-G)^{-1}h\rangle_1.
\tag{5}
\end{equation}

The density response and its centered second moment are
\begin{equation}
C_x(t)=\omega_\rho((\Phi_t\xi_x)\xi_0),\qquad
M(t)=\sum_x(x-vt)^2C_x(t).
\tag{6}
\end{equation}

Locality ensures convergence of these sums for every fixed time. No pointwise positivity of $C_x(t)$ is assumed. Define
\begin{equation}
u_f(t)=\int_0^tT_s f\,ds,\qquad K_f(t)=\|u_f(t)\|_1^2.
\tag{7}
\end{equation}

\noindent\textbf{Theorem 1 (Superdiffusive transport).}
For the dynamics of Section 1.1, let $0<\rho<1$, $p,q\geq 0$ and $p\ne q$. For every fixed $J\in\mathbb R$ and every fixed local energy rule $h$, in the infinite-volume stationary state,
\begin{equation}
\boxed{
R_G(f,z)=\Theta(z^{-1/3}),\qquad
K_f(t)=\Theta(t^{4/3}),\qquad
M(t)=\Theta(t^{4/3}).
}
\tag{8}
\end{equation}

Here $z\downarrow0$ through positive values and $t\to\infty$ through real times. The constants can depend on $p,q,\rho,J$ and the interaction. Each $\Theta$ statement means a positive lower bound and a finite upper bound with constants independent of $z$ or $t$ in the indicated asymptotic regime. The infinite-volume limit is taken first.

For the time square defined in Section 7.1, the particle-normalized Onsager quantity is $K_f(t)/t$. In the spin convention $s_i=2n_i-1$ of \cite{AD}, it is $4K_f(t)/t$. Hence
\begin{equation}
\boxed{
\mathfrak L_{\mathrm{AD}}(t)=\Theta(t^{1/3}),
\qquad \liminf_{t\to\infty}\mathfrak L_{\mathrm{AD}}(t)=+\infty.
}
\tag{9}
\end{equation}

Section 7 proves the current-projection condition directly, without a classification of extensive conserved quantities. The centered moment in (8) concerns a possibly signed response. A KPZ scaling profile and a limiting amplitude remain separate questions.

\section{Uniform finite-volume comparison}

\subsection{Stationarity, neutral algebra, and blocks}

First work on a ring of length $\ell\geq3$. Let $\mathcal L_\ell$ denote (1) on this ring and $N=\sum_i n_i$. Use the Bernoulli inner product
\[
\langle X,Y\rangle_\ell=\operatorname{Tr}(\rho_{\rho,\ell}X^\dagger Y)
\]
on $\{X:[X,N]=0\}$. Equivalently, work in any fixed-particle sector with its normalized Hilbert--Schmidt inner product. The Bernoulli space is the orthogonal mixture of these sectors.

On a ring,
\begin{equation}
\sum_iU_i^\dagger U_i
=\sum_i n_i(1-n_{i+1})
=\sum_i(1-n_i)n_{i+1}
=\sum_iU_iU_i^\dagger.
\tag{10}
\end{equation}

Acting on a sector identity, the Schr\"odinger dissipator sums the gain matrices minus the loss matrices. Equation (10) cancels the sum separately for each rate. This proves uniform-sector stationarity. Since the Hamiltonian preserves $N$, it also proves Bernoulli stationarity. Complete positivity and Schwarz's inequality then make the semigroup a contraction in this inner product. In detail, write $\Phi^\ell_t=e^{t\mathcal L_\ell}$. The Lindblad form gives complete positivity and unitality. Applying the two-by-two amplification to the positive block matrix with rows $(X^\dagger X,X^\dagger)$ and $(X,I)$, and taking its Schur complement, gives
\[
(\Phi^\ell_t X)^\dagger\Phi^\ell_t X\leq\Phi^\ell_t(X^\dagger X).
\]
Taking the stationary expectation proves the contraction. The same inequality implies operator-norm contractivity on the full matrix algebra.

Let $P$ project onto occupation-diagonal observables and let $Q=I-P$ inside the neutral algebra. The dissipator preserves these two subspaces. The Hamiltonian commutator is skew-adjoint and its $PP$ block vanishes. Consequently
\begin{equation}
\mathcal L_\ell=
\begin{pmatrix}
A&-V^\dagger\\
V&B
\end{pmatrix}.
\tag{11}
\end{equation}

Here $A$ is the classical ASEP backward generator with rates $p,q$ and $V=Q\,i[H,\cdot]P$. For this section alone, $H_{\mathrm{diag}}$ may be any self-adjoint diagonal operator. Locality and translation invariance are not used.

\subsection{Exact coercivity of neutral coherences}

The Hilbert-space adjoint of the dissipator exchanges $p$ and $q$. The anticommutator sums agree by (10). Its Hermitian part is therefore the symmetric exclusion dissipator with rate $r$ in each direction.

Consider a matrix unit $|x\rangle\langle y|$ with $x\ne y$ and $|x|=|y|$. For a directed bond $\gamma$, let $b_\gamma(x)$ indicate whether its hop is allowed in configuration $x$. The symmetric dissipator is a symmetric pair process. It moves both configurations when the same directed hop is possible in both, and kills at rate
\[
\frac r2\,m(x,y),\qquad
m(x,y)=\sum_\gamma|b_\gamma(x)-b_\gamma(y)|.
\]

Put $d_i=x_i-y_i$. Checking the binary values on one bond gives the exact identity
\[
|b_i^+(x)-b_i^+(y)|+|b_i^-(x)-b_i^-(y)|
=|d_i-d_{i+1}|.
\]

Hence
\begin{equation}
m(x,y)=\sum_i|d_i-d_{i+1}|\geq4.
\tag{12}
\end{equation}

Indeed, equal particle numbers and $x\ne y$ force the cyclic sequence $d_i$ to visit both $+1$ and $-1$, which requires total variation at least four. The conservative pair-process part is nonpositive as a quadratic form, and the killing rate is at least $2r=c$.

The compressed Hamiltonian part remains skew-adjoint. Thus
\begin{equation}
\boxed{
\operatorname{Re}B\leq-cI,\qquad
\|(z-B)^{-1}\|\leq\frac1{z+c}\quad(z>0).
}
\tag{13}
\end{equation}

The restriction to neutrality is essential. For $H_{\mathrm{diag}}=0$, the off-diagonal operator $|11\cdots1\rangle\langle00\cdots0|$ is stationary, so (13) is false on the entire operator algebra. The constant $c$ is sharp for the symmetric dissipator. In a one-particle sector, every distinct pair has four mismatches and no simultaneous moves.

\subsection{The coherent coupling is controlled by the classical Dirichlet form}

For diagonal $F$, the diagonal interaction commutes with $F$. Write $\pi$ for the uniform probability on a fixed particle sector, or its Bernoulli mixture. On a ring of length at least three, two distinct configurations related by a nearest-neighbour swap determine a unique undirected bond. Thus
\[
\|VF\|^2
=J^2\sum_x\pi(x)\sum_i
\mathbf1_{\{x_i\ne x_{i+1}\}}
|F(x^{i,i+1})-F(x)|^2.
\]

The classical Dirichlet form is
\[
\mathcal E_A(F)=-\operatorname{Re}\langle F,AF\rangle
=\frac r2\sum_x\pi(x)\sum_i
\mathbf1_{\{x_i\ne x_{i+1}\}}
|F(x^{i,i+1})-F(x)|^2.
\]

Thus
\begin{equation}
\boxed{\|VF\|^2=\frac{2J^2}{r}\mathcal E_A(F).}
\tag{14}
\end{equation}

Length two is excluded because the cyclic bond sum double-counts the same coherent swap. It would require a separate normalization.

\subsection{Schur complement and sharp abstract comparison}

On the diagonal subspace, block elimination in (11) gives
\begin{equation}
P(z-\mathcal L_\ell)^{-1}P
=(z-A+C_z)^{-1},\qquad
C_z=V^\dagger(z-B)^{-1}V.
\tag{15}
\end{equation}

The sign before $C_z$ is positive. The inverse of an accretive operator is accretive, so $\operatorname{Re}C_z\geq0$. Equations (13)--(14) imply
\begin{equation}
|\langle F,C_z H\rangle|
\leq k_z\sqrt{\mathcal E_A(F)\mathcal E_A(H)},\qquad
k_z=\frac{2J^2}{r(z+c)}
\leq\frac{J^2}{r^2}.
\tag{16}
\end{equation}

Set $S=zI-\operatorname{Re}A>0$. Conjugation by $S^{-1/2}$ gives
\[
T_0=I+K,\quad K^\dagger=-K,\qquad
T_1=T_0+C,\quad \operatorname{Re}C\geq0,\quad \|C\|\leq k_z.
\]

We use the following elementary lemma.

\noindent\textbf{Lemma 2.} Let $K,C$ be bounded operators on a complex Hilbert space and $k\ge0$. If $T_0=I+K$, $K^\dagger=-K$, and $T_1=T_0+C$ with $\operatorname{Re}C\geq0$ and $\|C\|\leq k$, then for every vector $h$,
\begin{equation}
\Gamma(k)^{-1}R_0\leq R_1\leq\Gamma(k)R_0,\qquad
\Gamma(k)=\left(\frac{\sqrt{k^2+4}+k}{2}\right)^2,
\tag{17}
\end{equation}
where $R_j=\operatorname{Re}\langle h,T_j^{-1}h\rangle$.

\noindent\emph{Proof.} Both $T_j$ and their adjoints have real part at least $I$. Thus $\|T_j x\|\ge\|x\|$ gives closed range, and the zero kernel of $T_j^\dagger$ gives dense range. Both inverses exist. For any invertible accretive $T$, with $D=\operatorname{Re}T$,
\[
\operatorname{Re}T^{-1}
=T^{-\dagger}DT^{-1}
=T^{-1}DT^{-\dagger}.
\]

If $D\geq I$, both $\|T^{-1}h\|^2$ and $\|T^{-\dagger}h\|^2$ are bounded by $\operatorname{Re}\langle h,T^{-1}h\rangle$. The resolvent identity therefore gives
\[
|R_1-R_0|
\leq|\langle T_1^{-\dagger}h,CT_0^{-1}h\rangle|
\leq k\sqrt{R_1R_0}.
\]

For $h\ne0$, put $s=\sqrt{R_1/R_0}$. Solving $|s^2-1|\leq ks$ gives the reciprocal endpoints in (17). The zero vector is immediate.

The constant is sharp for this abstract class. In one complex dimension, take $T_0=1+ib$, $C=ik$. Then
\[
\frac{R_1}{R_0}=\frac{1+b^2}{1+(b+k)^2}.
\]
For $k>0$ its critical points solve $b^2+kb=1$, giving the extrema $\Gamma(k)$ and $\Gamma(k)^{-1}$. For $k=0$ the ratio equals one. This sharpness statement concerns the abstract class. $\square$

Applying the lemma with $h=S^{-1/2}F$ proves
\begin{equation}
\boxed{
\Gamma(k_z)^{-1}R_A(F,z)
\leq R_{\mathcal L_\ell}(F,z)
\leq\Gamma(k_z)R_A(F,z)
}
\tag{18}
\end{equation}
for every diagonal $F$. All constants are independent of ring size, particle sector, density, and the magnitude of $H_{\mathrm{diag}}$. In particular, the comparison stays finite as $z\downarrow0$ for fixed $J$ and $c>0$.

\subsection{The off-diagonal part of the full resolvent}

The estimate on the isolated block $B$ extends to the coherence compression of the full resolvent. For $h\in Q$, let $w=(z-\mathcal L_\ell)^{-1}h$. Dissipativity and the block-preserving Hermitian dissipator give
\[
\operatorname{Re}\langle h,w\rangle
\geq(z+c)\|Qw\|^2.
\]

But $|\langle h,w\rangle|\leq\|h\|\|Qw\|$, so
\begin{equation}
\boxed{
\|Q(z-\mathcal L_\ell)^{-1}Q\|\leq\frac1{z+c},\qquad
|\langle h,(z-\mathcal L_\ell)^{-1}h\rangle|
\leq\frac{\|h\|^2}{z+c}.
}
\tag{19}
\end{equation}

This estimate is what prevents the coherent part of the projected current from canceling the divergent diagonal contribution.

\section{Thermodynamic limit in the covariance Hilbert space}

\subsection{Locality and convergence in the correct norm}

Bounded finite-range interactions satisfy the uniform locality hypotheses of Nachtergaele, Vershynina and Zagrebnov~\cite[Theorems 2 and 3]{NVZ}. We first relate the periodic dynamics to the exhaustion by open restrictions. In this section $T_{t,\ell}$ denotes $\Phi_t^\ell$ on the finite covariance space.

Fix $A$ supported in $[-d,d]$ and $0\le t\le T$. Let $\Lambda_R=[-R,R]$ and write $\Phi_t^{[R]}$ for the open restriction with all interactions supported in $\Lambda_R$. Embed this dynamics in a centered ring of length $\ell$ by acting trivially on the complement. For $R\le\ell/4$ and $R$ larger than the interaction range and $d$, Duhamel's identity gives
\[
\Phi_t^\ell A-\Phi_t^{[R]} A
=\int_0^t\Phi^\ell_{t-s}
      (\mathcal L_\ell-\mathcal L_{[R]})\Phi_s^{[R]} A\,ds .
\]

Terms entirely outside $\Lambda_R$ annihilate $\Phi_s^{[R]} A$. Only a bounded number of interactions crossing either boundary remain. Every such term kills the identity, has a uniform bound on its completely bounded norm and has support at distance at least $R-d-O(1)$ from the support of $A$. Apply \cite[Theorem 2]{NVZ} to the open dynamics, with the exterior spins idle. The finite-range bound is uniform for this family. Contractivity of the outer map gives
\[
\sup_{0\le t\le T}\|\Phi_t^\ell A-\Phi_t^{[R]} A\|_\infty
\le C_{A,T}e^{-\mu R}.
\]

The same argument compares $\Phi_t^{[R]}$ with any larger open restriction. Passing to the open thermodynamic limit by \cite[Theorem 3]{NVZ} gives the corresponding bound for $\Phi_t A$. Thus the periodic and open dynamics have the same local limit. The constants may be enlarged to include the finitely many smaller radii.

For a centered observable $A$ supported in $[-R,R]$, product-state independence gives
\begin{equation}
\|A\|_1^2
\leq(4R+1)\|A\|_\infty^2.
\tag{20}
\end{equation}

The Bernoulli conditional expectation $E_R$ fixes $\Phi_t^{[R]} A$ and has norm one. Consequently the truncation errors for both evolutions are at most $2C_{A,T}e^{-\mu R}$. These cuts preserve centering and neutrality. Set $E_{-1}=0$ for the base shell. We use stationarity for the ring and the limiting dynamics. No stationarity of the open restriction is required. The centered neutral differences
\[
\delta_R=(E_R-E_{R-1})\Phi_t A
\]
satisfy $\|\delta_R\|_\infty\leq C_t e^{-\mu R}$ after adjusting constants for the original support. Equation (20) gives
\begin{equation}
\|\delta_R\|_1
\leq\sqrt{4R+1}\,C_t e^{-\mu R}.
\tag{21}
\end{equation}

The shell series converges absolutely in $\mathcal H_1$. The estimates are uniform for $t$ in every compact time interval. This defines $T_tA$ as a covariance-space vector and controls its truncation tails.

On a ring let $A_\ell=\ell^{-1/2}\sum_i\tau_i A$. Its static norm equals $\|A\|_1$ once the ring is sufficiently long. Take $R_\ell=\lfloor(\ell-1)/4\rfloor$. For each shell of radius $R$ at most $R_\ell$ there are at most $4R+1$ overlapping translates. The discarded extensive remainder has covariance norm at most $2\sqrt\ell\, C_{A,T}e^{-\mu R_\ell}$ by the triangle inequality. Fixed truncations converge in operator norm on a fixed support. By (20) their covariance norms converge too. Removing the summable tails gives
\begin{equation}
\langle A_\ell,T_{t,\ell}B_\ell\rangle_\ell
\longrightarrow\langle A,T_tB\rangle_1
\tag{22}
\end{equation}
and the corresponding inner products with both arguments evolved converge. The latter point is essential for passing the contraction inequality.

Finite-volume complete positivity, stationarity, and Schwarz's inequality give $\|T_{t,\ell}A_\ell\|_\ell\leq\|A_\ell\|_\ell$. Taking the limit proves $\|T_tA\|_1\leq\|A\|_1$. Thus null classes stay null and the evolution extends by continuity to a contraction on the completed quotient. To check the semigroup law, approximate $T_s A$ by a local class $B$. By (22) and its two-evolved version, $\|T_{s,\ell}A_\ell-B_\ell\|_\ell\to\|T_s A-B\|_1$. The finite semigroup law and contraction therefore give $\|T_{t+s}A-T_t B\|_1\le\|T_s A-B\|_1$. Letting $B\to T_s A$ proves the claim on a dense set.

Operator-norm continuity of each fixed local truncation, combined with the compact-time uniform shell bound, proves continuity of $T_tA$ in $\mathcal H_1$ for local $A$. Contraction and density extend strong continuity to the completed space. For local $A$, the generator $GA$ is a finite sum of local observables. Pair the finite Duhamel identity with a local test vector and apply (22) to $GA$. Contraction supplies a time-independent bound on the compact integration interval. By density, $T_t A-A=\int_0^t T_s(GA)\,ds$. In particular,
\[
\|T_tA-A\|_1\leq t\|GA\|_1.
\]

Dividing the integral identity by $t$ and taking $t\downarrow0$ identifies the generator on local classes. The Hilbert adjoint is obtained from the reverse-rate, reverse-Hamiltonian periodic dynamics by the same argument.

\subsection{Resolvent convergence and order of limits}

For fixed $z>0$,
\[
\langle A_\ell,(z-\mathcal L_\ell)^{-1}B_\ell\rangle_\ell
=\int_0^\infty e^{-zt}
\langle A_\ell,T_{t,\ell}B_\ell\rangle_\ell\,dt.
\]

The absolute integrand is at most $e^{-zt}\|A_\ell\|_\ell\|B_\ell\|_\ell$, which has an integrable majorant independent of large $\ell$. Dominated convergence and (22) give scalar resolvent convergence.

Let $\mathcal D$ be the closed span of classes of diagonal local observables. Use on each site the basis of the identity, centered density and the two matrix units that change occupation. The closed span of the neutral tensor products in this basis containing an off-diagonal factor equals $\mathcal D^\perp$. Indeed these two spans are orthogonal by the product state, and their sum contains the dense image of the local space. Write $Q$ for the orthogonal projection onto $\mathcal D^\perp$. For two independently chosen local coherence inputs $h,k$, the finite-sector vector estimate in (19) and Cauchy--Schwarz in the Bernoulli mixture give
\[
|\langle h_\ell,(z-\mathcal L_\ell)^{-1} k_\ell\rangle_\ell|
\le \frac{\|h_\ell\|_\ell\|k_\ell\|_\ell}{z+c}.
\]

Pass to the limit at fixed $z>0$ and extend both arguments by continuity. Testing with $k=Qy$ and $h=Q(z-G)^{-1}Qy$ gives $\|Q(z-G)^{-1}Q\|\le(z+c)^{-1}$, including the case $h=0$. The diagonal quadratic-form comparison (18) extends to $\mathcal D$ by the same density argument with a single input.

The order is explicitly
\begin{equation}
\ell\longrightarrow\infty\ \text{at fixed }z>0,
\qquad\text{then}\qquad z\downarrow0.
\tag{23}
\end{equation}

This order is substantive. For
\[
F_\ell=-\frac a{\sqrt\ell}\sum_i\xi_i\xi_{i+1},
\qquad S=N-\ell\rho,
\]
the finite grand-canonical conditional expectation is
\[
\mathbb E[F_\ell\mid N]
=-\frac{a\{S^2+(2\rho-1)S-\ell\chi\}}
{\sqrt\ell(\ell-1)}.
\]

Its exact squared norm is $2a^2\chi^2/(\ell-1)$. Since functions of $N$ are fixed by both generators, this contributes
\begin{equation}
\frac{2a^2\chi^2}{(\ell-1)z}
\tag{24}
\end{equation}
to the finite-ring projected-current resolvent. It vanishes at fixed $z$ as $\ell\to\infty$ but cannot be ignored if the limits are reversed. At $\ell=3$, the entire diagonal source is such a conserved function. In particular every fixed ring has a lower bound proportional to $z^{-1}$, excluding the two-sided $z^{-1/3}$ law.

There is a useful positive statement in the other order of quantifiers. Write $R_\ell(z)$ for the real response of the normalized sum of the projected current on the ring. By (8) and fixed-frequency convergence there are constants $a_*,b_*,z_*>0$ such that
\[
  0<z<z_* \quad\Longrightarrow\quad
    \exists\,\ell_0(z)\ \ \forall\,\ell\ge\ell_0(z),\qquad
     a_* z^{-1/3}\le R_\ell(z)\le b_* z^{-1/3}.
\]
Indeed, halve a lower constant in (8), double an upper one and apply convergence at that $z$. This consequence of Theorem 1 gives no rate for $\ell_0(z)$ and is not used to prove the theorem.

\section{Classical exponent and the projected current}

\subsection{Current normalization}

The continuity equation from (1) is $Gn_i=j_{i-1}-j_i$. The diagonal current expands exactly as
\begin{equation}
j_i^D=a\chi+r(\xi_i-\xi_{i+1})
+\frac v2(\xi_i+\xi_{i+1})-a\xi_i\xi_{i+1}.
\tag{25}
\end{equation}

After subtracting $\bar j$ and $v\xi_i$, only $f_D$ remains modulo a gradient. The coherent part is $f_Q$. This projection matters even on the line. The density class is fixed by both semigroups and is orthogonal to $f$ (Section 6.2). Thus $R_G([j_0-\bar j],z)=v^2\chi/z+R_G(f,z)$. For $v\ne0$, subtracting only the mean leaves a pole. Product-state contractions give
\begin{equation}
\|f_D\|_1^2=a^2\chi^2,\qquad
\|f_Q\|_1^2=2J^2\chi,\qquad
\langle f_D,f_Q\rangle_1=0.
\tag{26}
\end{equation}

For the translates of $f_D=-a\xi_0\xi_1$ and $f_Q=-iJ(U_0-U_0^\dagger)$, terms on distinct bonds have zero covariance. This gives (26) for the normalized extensive sums on every ring of length at least three. The statement refers to these representatives after removal of the mean, density and gradient terms. For the unprojected currents this would fail. At $p=1$ and $q=J=0$ one has $j_i j_{i+1}=0$ and $\omega_\rho(j_i)=\chi$, so the adjacent covariance is $-\chi^2$.

\subsection{The classical estimate and its normalization}

For stationary nearest-neighbour ASEP, Bal{\'a}zs and Sepp\"al\"ainen~\cite[Theorem 2.2 and Corollary 2.4]{BS} prove
\begin{equation}
D_A(t)=\Theta(t^{1/3}),
\tag{27}
\end{equation}
where $D_A(t)$ is the centered density second moment divided by $\chi t$. For $p>q$, divide both rates by $c$ and run the normalized process for time $ct$. The characteristic displacement is unchanged, and $D_A(t)=cD_{\rm norm}(ct)$. For $p<q$ a reflection exchanges the two directions and leaves the centered second moment invariant. The argument includes the one-way cases.

The Green--Kubo and Laplace identities in \cite[Equations (1.22)--(1.25)]{QV} give, in our units,
\begin{equation}
R_A(f_D,z)=
\frac\chi2\left[
z^2\int_0^\infty e^{-zt}tD_A(t)\,dt-c
\right].
\tag{28}
\end{equation}

In \cite[Equation (1.15)]{QV} the jump law has total rate one. For rates $p/c,q/c$, the two nearest-neighbour products agree modulo translation, so their source is $w_0=a\xi_0\xi_1/(c\chi)=-f_D/(c\chi)$ in $\mathcal H_1$. Since $(z-A)^{-1}=c^{-1}(z/c-A/c)^{-1}$, we have $R_A(f_D,z)=c\chi^2 R_{A/c}(w_0,z/c)$. Together with $D_A(t)=cD_{\rm norm}(ct)$ this gives (28).

Substitute the two-sided bound (27) into (28), then set $u=zt$. The integral of $e^{-u}u^{4/3}$ is $\Gamma(7/3)$. The bounded-time part contributes $O(z^2)$. The constant subtraction cannot cancel the divergent leading order. Thus
\begin{equation}
\boxed{R_A(f_D,z)=\Theta(z^{-1/3}).}
\tag{29}
\end{equation}

The implication is Abelian and requires no sign for the current autocorrelation. In Section 6 we also derive (28) by specializing (48) to $J=0$ and diagonal inputs. The identity there uses only conservation and locality, so this second derivation is independent of the growth estimate.

\subsection{Transfer to the quantum generator and coherent current}

Equation (18), after the thermodynamic limit, transfers (29) to $R_G(f_D,z)$. Equation (19) gives
\begin{equation}
0\leq R_G(f_Q,z)\leq\frac{2J^2\chi}{z+c}=O(1).
\tag{30}
\end{equation}

The Hermitian part of $(z-G)^{-1}$ is positive. Its quadratic form therefore defines a seminorm and obeys
\begin{equation}
\left|\sqrt{R_G(f,z)}-\sqrt{R_G(f_D,z)}\right|
\leq\sqrt{R_G(f_Q,z)}.
\tag{31}
\end{equation}

Since the diagonal quadratic form diverges, (30)--(31) imply
\begin{equation}
R_G(f,z)=\Theta(z^{-1/3}),
\qquad
\frac{R_G(f,z)}{R_G(f_D,z)}\longrightarrow1.
\tag{32}
\end{equation}

The ratio in (32) compares two sources under the quantum generator. It does not assert equality of the quantum and classical asymptotic amplitudes.

For completeness, explicit finite-$z$ bounds are
\[
\left(
\sqrt{\frac{R_A(f_D,z)}{\Gamma(k_z)}}-
\sqrt{\frac{2J^2\chi}{z+c}}
\right)_+^2
\leq R_G(f,z)
\]
and
\begin{equation}
R_G(f,z)\leq
\left(
\sqrt{\Gamma(k_z)R_A(f_D,z)}+
\sqrt{\frac{2J^2\chi}{z+c}}
\right)^2.
\tag{33}
\end{equation}

These estimates are nonperturbative in every fixed finite $J$.

\section{An elementary Abel--Ces\'aro comparison for contractions}

\subsection{The integrated-orbit theorem}

In this section $q(z)$ denotes a scalar response. The jump rates play no role in the abstract argument.

\noindent\textbf{Theorem 3.} Let $(T_t)_{t\geq0}$ be a strongly continuous contraction semigroup on a complex Hilbert space, with generator $G$. Fix $f$ and suppose that for some $c_0,C_0,z_0>0$
\begin{equation}
c_0z^{-\alpha}\leq q(z):=
\operatorname{Re}\langle f,(z-G)^{-1}f\rangle
\leq C_0z^{-\alpha}
\quad(0<z\leq z_0),
\qquad0<\alpha<1.
\tag{34}
\end{equation}

Then, with $\beta=(1+\alpha)/2$,
\begin{equation}
\|(z-G)^{-1}f\|=\Theta(z^{-\beta}),\qquad
\left\|\int_0^tT_sf\,ds\right\|=\Theta(t^\beta).
\tag{35}
\end{equation}

No normality, reversibility, time-reflection symmetry, monotonicity of $q$, or positivity of the time correlation is required.

\noindent\emph{Resolvent upper bounds.} Put $R_z=(z-G)^{-1}$. Dissipativity gives
\[
q(z)\geq z\|R_zf\|^2.
\]

The adjoint semigroup is also a strongly continuous contraction semigroup on a Hilbert space, and its scalar real quadratic form is the same $q(z)$. Therefore
\begin{equation}
\|R_zf\|,\ \|R_z^\dagger f\|
\leq \sqrt{C_0}\,z^{-\beta}.
\tag{36}
\end{equation}

Resolvent vectors are in the generator domains, so these energy inequalities are valid for unbounded generators.

\noindent\emph{Resolvent lower bound.} Choose a fixed $b>1$ such that $C_0b^{-\alpha}\leq c_0/2$. For sufficiently small $z$,
\[
q(z)-q(bz)\geq(c_0/2)z^{-\alpha}.
\]

The resolvent identity and (36) give
\[
\begin{aligned}
q(z)-q(bz)
&=(b-1)z\operatorname{Re}
\langle R_z^\dagger f,R_{bz}f\rangle\\
&\leq(b-1)\sqrt{C_0}\,z^{1-\beta}\|R_{bz}f\|.
\end{aligned}
\]

Relabeling $w=bz$ yields
\begin{equation}
\|R_wf\|\geq k w^{-\beta},\qquad
k=\frac{c_0b^\beta}{2(b-1)\sqrt{C_0}}>0.
\tag{37}
\end{equation}

Both scale parameters in this proof are fixed constants, independent of time and frequency.

\noindent\emph{Time-integral upper bound.} Put $u(t)=\int_0^tT_sf\,ds$ and $F(t)=\|u(t)\|$. For $g=R_zf$,
\[
u(t)=(I-T_t)g+z\int_0^tT_sg\,ds.
\]

Thus $F(t)\leq(2+zt)\|g\|$. Taking $z=1/t$ gives $F(t)\leq3\sqrt{C_0}\,t^\beta$ for large $t$. At short times use $F(t)\leq t\|f\|$ and $\beta<1$. Increasing a constant gives the global bound
\begin{equation}
F(t)\leq C_1t^\beta\qquad(t>0).
\tag{38}
\end{equation}

\noindent\emph{Lower bound at every large time.} The integrated orbit is a cocycle satisfying
\[
u(t+s)=u(t)+T_tu(s).
\]

Consequently $F$ is subadditive. Write $s=nt+r$ with $0\leq r<t$. Equation (38) gives
\[
F(s)\leq(s/t)F(t)+C_1t^\beta.
\]

Bochner integration and Fubini yield
\[
R_zf=z\int_0^\infty e^{-zs}u(s)\,ds.
\]

Therefore
\begin{equation}
\|R_zf\|\leq \frac{F(t)}{zt}+C_1t^\beta.
\tag{39}
\end{equation}

Choose a fixed $B\geq1$ with $kB^\beta\geq2C_1$, and put $z=1/(Bt)$. Combining (37) and (39),
\[
F(t)\geq\frac{kB^\beta-C_1}{B}t^\beta
\geq\frac{k}{2}B^{\beta-1}t^\beta
\]
for all sufficiently large $t$. This proves (35). $\square$

The last step controls possible oscillatory cancellation. If $u(t)$ were too small at some large time, the cocycle and contraction would force its values at all multiples of that time to be small, contradicting the resolvent lower bound at the larger fixed time scale $Bt$.

\subsection{A related covariance integral}

Define
\[
c_f(t)=\langle f,T_tf\rangle\quad(t\geq0),\qquad
c_f(-t)=\overline{c_f(t)},
\]
\begin{equation}
W_f(t)=2\int_0^t(t-s)\operatorname{Re}c_f(s)\,ds.
\tag{40}
\end{equation}

The extension $c_f$ is positive definite. One direct proof orders times $t_1<\cdots<t_n$, takes upper-triangular block kernel $T_{t_j-t_i}$ and its adjoint below the diagonal, and defines backwards
\[
x_n=v_n,\qquad x_i=v_i+T_{t_{i+1}-t_i}x_{i+1}.
\]

The block quadratic form is
\[
\|x_1\|^2+\sum_{i=2}^n
\left(\|x_i\|^2-\|T_{t_i-t_{i-1}}x_i\|^2\right)\geq0.
\]

Take $v_i$ to be scalar multiples of $f$ and combine coefficients at equal times. Strong continuity gives continuity at the origin. Bochner's theorem provides a finite positive measure $\mu$ such that
\begin{equation}
q(z)=\int_{\mathbb R}\frac{z}{z^2+\omega^2}\,d\mu(\omega),
\qquad
W_f(t)=\int_{\mathbb R}
\frac{2(1-\cos\omega t)}{\omega^2}\,d\mu(\omega).
\tag{41}
\end{equation}

Indeed, write $c_f(s)=\int e^{i\omega s}\,d\mu(\omega)$. Integration of $\cos(\omega s)$ against $e^{-zs}$ gives the first kernel and integration against $2(t-s)$ on $[0,t]$ gives the second. Finiteness of $\mu$ justifies both interchanges. The second integrand is $t^2$ at $\omega=0$. For $x\ne0$,
\[
\frac{2(1-\cos x)}{x^2}
\leq\min(1,4/x^2)\leq\frac5{1+x^2},
\]
so for $t>0$ we obtain
\begin{equation}
0\leq W_f(t)\leq5tq(1/t).
\tag{42}
\end{equation}

There is also an exact energy identity. The vector $u(t)$ lies in $D(G)$ and $Gu(t)=T_tf-f$. Writing $\mathcal E_G(h)=-\operatorname{Re}\langle h,Gh\rangle\geq0$, differentiation gives
\[
\frac d{dt}\|u(t)\|^2
=2\operatorname{Re}\langle f,u(t)\rangle
-2\mathcal E_G(u(t)).
\]

But $W_f'(t)=2\operatorname{Re}\langle f,u(t)\rangle$. Hence
\begin{equation}
\boxed{
W_f(t)=\|u(t)\|^2+
2\int_0^t\mathcal E_G(u(s))\,ds
\geq\|u(t)\|^2.
}
\tag{43}
\end{equation}

Theorem 3 and (42)--(43) prove
\begin{equation}
W_f(t)=\Theta(t^{1+\alpha}).
\tag{44}
\end{equation}

This comparison gives no pointwise decay law for the instantaneous current correlation.

\section{Exact density-spreading identities}

\subsection{Forward and adjoint currents}

The Hilbert adjoint dynamics reverses the rates and the Hamiltonian sign. Its current is
\[
j_i^{\,b}=+iJ(U_i-U_i^\dagger)
+q n_i(1-n_{i+1})-p(1-n_i)n_{i+1}.
\]

The exact local relation is
\begin{equation}
\boxed{j_i^{\,b}=-j_i+c(n_i-n_{i+1}).}
\tag{45}
\end{equation}

Thus the adjoint current becomes the negative forward current only after passage to the zero-wave-number covariance quotient. The gradient must be retained in local equations.

\subsection{Density moments and Green--Kubo}

Let $M_k(t)=\sum_xx^kC_x(t)$ for $k=0,1,2$. The locality bounds used in Section 3 have exponential spatial tails at fixed time, also for the finitely many local generator insertions needed here. They justify differentiating these polynomially weighted sums twice on compact time intervals.

Summing the continuity equation gives $M_0'(t)=0$. Weighting it by $x$ gives $M_1'(t)=\langle T_t[j_0-\bar j],[\xi_0]\rangle_1$. The adjoint continuity equation fixes the density class, because the spatial gradient vanishes in the quotient. Hence this pairing is independent of time. At time zero it equals $v\chi$ by (4) and product independence. Since $C_x(0)=\chi\mathbf1_{\{x=0\}}$, we obtain
\begin{equation}
M_0(t)=\chi,\qquad M_1(t)=\chi vt,\qquad
M(t)=M_2(t)-\chi v^2t^2.
\tag{46}
\end{equation}

The first continuity equation gives
\[
M_2'(t)=\sum_x(2x+1)\,
\omega_\rho((\Phi_t(j_x-\bar j))\xi_0).
\]

To differentiate again, move the generator to $\xi_0$ using the adjoint on $\mathcal H_0$ and use $G^\dagger n_0=j_{-1}^{\,b}-j_0^{\,b}$. Translation invariance changes the term with $j_{-1}^{\,b}$ into a term with $j_0^{\,b}$ and index $x+1$. The difference between the two weights is $-2$. Therefore
\[
M_2''(t)
=-2\langle T_t(j-\bar j),j^{\,b}-\omega_\rho(j^{\,b})\rangle_1
=2\operatorname{Re}\langle j-\bar j,T_t(j-\bar j)\rangle_1.
\]

The second equality uses (45) and the vanishing gradient class. The density class $\xi$ is fixed by both semigroups, and $\langle \xi,f\rangle_1=0$. Subtracting the ballistic term in (46) yields
\begin{equation}
\boxed{M''(t)=2\operatorname{Re}\langle f,T_tf\rangle_1.}
\tag{47}
\end{equation}

The initial distribution gives $M(0)=0$. In the formula for $M_2'(0)$ only the bonds at $0$ and $-1$ contribute. Their pairings with $\xi_0$ are $\chi(r+v/2)$ and $\chi(-r+v/2)$ by (25), with weights $1$ and $-1$. This gives the right derivative $M'(0)=2r\chi=c\chi$. Integrating (47) twice and taking the Laplace transform gives
\begin{equation}
\boxed{
M(t)=c\chi t+W_f(t),\qquad
\int_0^\infty e^{-zt}M(t)\,dt=
\frac{c\chi+2R_G(f,z)}{z^2}.
}
\tag{48}
\end{equation}

Apply Theorem 3 and (42)--(43) with $\alpha=1/3$ to obtain
\[
K_f(t)\leq W_f(t)\leq5tR_G(f,1/t),
\]
and both outer expressions are of order $t^{4/3}$. Equation (48) proves the pointwise statement $M(t)=\Theta(t^{4/3})$. The contact term $c\chi t$ is subleading.

A second-moment length defined by $\sqrt{M(t)/\chi}$ is therefore of order $t^{2/3}$. Since the response is not assumed nonnegative, this is explicitly a second-moment statement and does not by itself identify the shape or tightness of a rescaled profile.

\section{The Onsager quantity and the irreversibility subtraction}

\subsection{Exact double-time expression}

The covariance-space double-time quantity in \cite[Equation (49)]{AD} is, in particle normalization,
\begin{equation}
\mathfrak L_n(t)
=\frac1t\int_0^t\int_0^t
\langle T_sf,T_{s'}f\rangle_1\,ds\,ds'
=\frac{K_f(t)}{t}.
\tag{49}
\end{equation}

The two times evolve separately, so replacing the integrand by a stationary function of the time difference would require further justification. Equations (35) and (49) give
\begin{equation}
\mathfrak L_n(t)=\Theta(t^{1/3})\longrightarrow+\infty.
\tag{50}
\end{equation}

In the convention of the published version of \cite[Equations (49)--(51) and (57)]{AD}, with $s_i=2n_i-1$, the spin susceptibility is $4\chi$. The spin current is $2j_i$ and its spatial connected pairing with spin density is $4\chi v$. Hence the projected spin-current representative is $j_i^-=2j_i-vs_i$, with any constant removed by connected covariance. Its class is $2f$. Here $\omega_\rho^c(A,B)=\omega_\rho(AB)-\omega_\rho(A)\omega_\rho(B)$. Denote by $\mathfrak L_{\rm AD}(t)$ the finite-window expression at time $t>0$. Then
\[
\mathfrak L_{\rm AD}(t)
=\frac1t\int_0^t\!\int_0^t
\sum_x\omega_\rho^{\,c}\big(\Phi_s j^-_x,\Phi_u j^-_0\big)\,du\,ds
=\frac{4K_f(t)}t .
\]

The transport coefficient in the cited convention is the lower limit of this finite-window expression. Section 7.3 verifies the projection needed for the current in this model.

\subsection{Direct check against forward-backward density spreading}

Define
\begin{equation}
M_{\mathrm{fb}}(t)=
\sum_xx^2\,\omega_\rho((\Phi_t\xi_x)(\Phi_t\xi_0))
=\sum_xx^2\langle \Phi_t^\dagger \Phi_t\xi_x,\xi_0\rangle_0.
\tag{51}
\end{equation}

For each site put $U_{j,i}(t)=\int_0^t\Phi_s(j_i-\bar j)\,ds$ and let $U_j(t)=[U_{j,0}(t)]$. Integrated continuity gives
\[
\Phi_t\xi_i-\xi_i=U_{j,i-1}(t)-U_{j,i}(t).
\]

For a centered self-adjoint local or exponentially localized $D$, form $\sum_x e^{ikx}\langle\tau_x D,D\rangle_0$. Apply this quadratic form to both sides of the preceding identity. For each correlation $a_x$ occurring here, exponential localization gives $\sum_x(1+x^2)|a_x|<\infty$ uniformly on the integration interval. Consequently
\[
 \sum_x e^{ikx}a_x
 =\sum_x a_x+ik\sum_x x a_x-\tfrac12 k^2\sum_x x^2 a_x+o(k^2).
\]
This follows by differentiating twice under the sum and using continuity of the second derivative at zero. The left side has coefficients from the forward--backward correlation, the initial atom and the two cross terms $-C_x(t)-C_{-x}(t)$. Its $k^2$ coefficient is $M_2(t)-M_{\mathrm{fb}}(t)/2$. On the right the gradient contributes $|e^{ik}-1|^2=k^2+O(k^4)$, so the coefficient is $\|U_j(t)\|_1^2$. Hence
\[
M_2(t)-\frac12M_{\mathrm{fb}}(t)=\|U_j(t)\|_1^2.
\]

Since $U_j(t)=tv\xi+u_f(t)$ with orthogonal summands,
\begin{equation}
\boxed{
M(t)-\frac12M_{\mathrm{fb}}(t)=K_f(t).
}
\tag{52}
\end{equation}

By (46), the weight $x^2-(vt)^2$ in \cite[Equation (59)]{AD} gives the same sum as $(x-vt)^2$. Multiplying (52) by $4/t$ therefore gives the difference of the two finite-time expressions in \cite[Equations (58)--(62)]{AD}, before taking the lower limit. Combining (43), (48), and (52) makes the two pieces explicit. We obtain
\begin{equation}
\begin{aligned}
M(t)&=c\chi t+K_f(t)
+2\int_0^t\mathcal E_G(u_f(s))\,ds,\\
\frac12M_{\mathrm{fb}}(t)&=c\chi t
+2\int_0^t\mathcal E_G(u_f(s))\,ds.
\end{aligned}
\tag{53}
\end{equation}

Thus the subtraction cannot remove the order-$t^{4/3}$ integrated-current contribution. For $s_i=2n_i-1$, all density covariance moments and current squared norms acquire a factor four, proving (9).

\subsection{Projection onto the full fixed space}

Let $\mathcal F$ be the common fixed subspace of a contraction semigroup. It is reducing. Indeed, if $T_tx=x$, equality in the contraction norm implies $T_t^\dagger T_tx=x$, hence $T_t^\dagger x=x$ as well. Both the fixed subspace and its orthogonal complement are invariant under both semigroups.

Let $P_{\mathcal F}$ be its orthogonal projection. Positivity of the real resolvent form on the complementary subspace gives
\[
R_G(f,z)\geq\frac{\|P_{\mathcal F}f\|_1^2}{z}.
\]

But (32) is $o(z^{-1})$, so $P_{\mathcal F}f=0$. After subtraction of the density component, the physical current has no component along any other extensive fixed vector.

To pass beyond the neutral sector, form $\mathcal H_1^{\rm all}$ by (2) using all centered local matrices. The argument of Section 3.1 applies unchanged to this space. It uses the full Schwarz inequality, stationarity and locality. No traciality is needed. Conjugating local matrices by $e^{i\theta N}$ on their support preserves the state and intertwines the dynamics. These unitaries extend to the completion, continuously in $\theta$ by density. Their average is the orthogonal projection onto the neutral space, since it keeps precisely the neutral part of each local matrix. For any fixed vector $q$ its average $q_0$ is therefore fixed and $\langle f,q\rangle_1=\langle f,q_0\rangle_1=0$. This gives the full current-projection condition for (49).

This proves the condition on the current. It does not classify all conserved quantities or prove a general statement about quantum chaos.

\section{Relation to earlier work and scope}

\subsection{Coherent exclusion and the comparison estimate}

Liu et al.~\cite[Eq.~(15)]{Liu} give a population--coherence Schur complement for the coherent XXZ--ASEP chain and present evidence for KPZ scaling. The estimates (13)--(19) bound the resulting correction uniformly in volume, allowing the comparison to pass to the infinite chain. Our estimates cover the second-moment exponent for arbitrary fixed local diagonal energies. They leave the shape of the rescaled correlations open.

Essler and Piroli~\cite{EP} study the separation of off-diagonal sectors at zero coherent hopping and the exceptional polarized coherences. Temme, Wolf and Verstraete~\cite{TWV} combine coherent hopping with exclusion jumps in boundary-driven transport. Here we study the stationary infinite-volume response and its integrated current.

\subsection{Parameter boundaries}

\begin{itemize}\setlength{\itemsep}{2pt}\setlength{\parsep}{0pt}
\item The rates must be asymmetric for the $1/3$ conclusion. The finite comparison remains valid at $p=q$, but the classical asymmetric source then vanishes.
\item Endpoint densities $\rho=0,1$ are excluded. Their susceptibility is zero.
\item We fix $c=p+q>0$. For $J\ne0$ the bound $k_z\le 4J^2/c^2$ deteriorates as $c\downarrow0$. At $J=0$ the comparison factor equals one.
\item Every finite $J$ is allowed, but the bounds do not quantify a sharp large-$J$ crossover time or justify an interchange of $J\to\infty$ and $t\to\infty$.
\item Diagonal interactions may be strong and need not be reflection symmetric. Finite range and uniform local bounds are used for the infinite-volume construction.
\item The proof concerns this exclusion-jump structure. It does not settle all charge-conserving Lindbladians in the wider family of \cite{AD}.
\item The result is an order bound. It does not prove convergence of $t^{-4/3}M(t)$ or $t^{-1/3}\mathfrak L_{\mathrm{AD}}(t)$.
\item In each finite sector the comparison also holds for Hermitian hopping matrices with off-diagonal entries supported on allowed nearest-neighbour swaps and bounded in modulus by $J_*$. Use $J_*$ in the comparison constant. The thermodynamic transport theorem here treats uniform real hopping $J$.
\end{itemize}

\section{Formal verification}

The Lean 4 project proves all three named results. The main proof takes $\rho,p,q,J$, a natural radius, a real energy rule on the binary words in that window, and the conditions $0<\rho<1$, $p,q\geq0$, $p\ne q$. It constructs the infinite-volume observables and proves the growth estimates from these data.

\begin{center}
\small
\begin{tabular}{@{}ll@{}}
\toprule
Result & Lean declaration\\
\midrule
Theorem 1, (8)--(9) & \texttt{PHY49.P01.theorem\_one}\\
Lemma 2, (17) & \texttt{PHY49.L23.lemma\_two}\\
Theorem 3, (34)--(35) & \texttt{PHY49.L23.theorem\_three}\\
\bottomrule
\end{tabular}
\end{center}

\paragraph{Identifying the physical quantities.}
The four limits in \lname{PHY49.L25.RawLimits} specify the real resolvent in (5) for $f$, the two density kernels in (6) and (51), and the spin-current pairing at independent times in Section 7.1. Ring index $n$ means length $n+3$. The proof of \lname{PHY49.L26.manuscript} constructs common witnesses, proves summability and integrability, and identifies the generator solution. The declarations \lname{PHY49.L25.unique\_on\_domain} and \lname{PHY49.L25.challenge} give uniqueness and the conclusions for all compatible limits on the physical domains.

\paragraph{Two routes to the estimates.}
The proof in Section 3 compares open and periodic systems using a locality theorem. The Lean proof derives the necessary shell estimates directly from finite dynamics and product-state conditional expectations. Similarly, Section 4 invokes the classical ASEP estimates. In the formalization, a single discrepancy in a coupled pair of processes represents the density covariance divided by $\chi$. Stationary current estimates and upper and lower fluctuation bounds give (27), and a finite-volume Green--Kubo argument yields (28). Thus the external results used in the exposition do not enter the formal proof as axioms.

\paragraph{Checking the proof.}
The supplement maps each numbered equation to Lean declarations and includes instructions for kernel replay. All three named results use only \lname{propext}, \lname{Classical.choice} and \lname{Quot.sound}. The \texttt{crosscheck/} proofs reconstruct the ring measurements, distinguish the current normalizations and identify the generator by its right derivative. Lean checks the formal propositions. Interpreting the definitions and matching them to the prose still require mathematical judgment.

\paragraph{Relationship to the longer manuscript.}
This is a standalone account of the infinite-line result in Chapter 1 of our draft \emph{Quantum superdiffusion and the periodic KPZ spectrum}. The proofs are independent of the later chapters. The formal verification covers this paper alone.

\paragraph{AI disclosure.}
The mathematical results, proofs and entire text of this manuscript were generated by OpenAI's ChatGPT under human supervision.

\phantomsection

\end{document}